\documentclass[conference,compsoc]{IEEEtran}

\ifCLASSOPTIONcompsoc
  \usepackage[nocompress]{cite}
\else
  \usepackage{cite}
\fi

\usepackage{amsmath,amssymb,amsfonts,amsthm} % Lots of useful math, symbols, etc.
\usepackage{comment}                         % Comment environment---nothing within is typeset
\usepackage{ifthen}                          % One of many approaches to simple conditionals when writing macros
\usepackage{minibox}                         % Alignment/frame-supporting wrapper around \vbox{\hbox{...}...\hbox{...}}
\usepackage{multirow}                        % Row-spanning table cells
\usepackage{suffix}                          % Macros with non-alphabetic suffixes (Requires e-TeX)
\usepackage{graphicx}                        % \includegraphics command to include images
\usepackage{xargs}                           % \newcommandx command for defining commands with default args
\usepackage[]{hyperref} % Hyperlinks
\usepackage[capitalise]{cleveref}            % \cref for automatically using the right word for refs
\usepackage{hyphenat}                        % \hyp{} for line-wrappable hyphen, plus redefines \_ to be line-wrappable
\usepackage{subcaption}                      % \subcaption command for captioning subfigures
\usepackage{fancyvrb}                        % Verbatim environment: less brittle than \verb
\usepackage{supertabular}                    % supertabular environment: allows tables to flow to next page
\usepackage{xspace}                          % fixes space after text-only macros
\usepackage{microtype}                       % typographical refinements
\usepackage{array}                           % \newcolumntype{}
\usepackage{enumitem}                        % for CompactItemize
\usepackage{listings}
\usepackage{colortbl}
\usepackage{makecell}
\usepackage{booktabs}

\hypersetup{breaklinks=true}

\newcommand\ie{i.e.,\xspace}
\newcommand\eg{e.g.,\xspace}

\newcommand{\ignore}[1]{}

\newcommand{\para}[1]{\vspace{0.5em}\noindent\textbf{{#1.}\xspace}}
\newcommand{\paraq}[1]{\vspace{0.5em}\noindent\textbf{{#1?}\xspace}}

\def\dash---{\kern.16667em---\penalty\exhyphenpenalty\hskip.16667em\relax}

\newcommand\calli{\texttt{call}\xspace}
\newcommand\reti{\texttt{ret}\xspace}

\newenvironment{CompactItemize}%
  {\begin{list}{$\blacktriangleright$}%
    {\leftmargin=\parindent \itemsep=2pt \topsep=2pt
     \parsep=0pt \partopsep=0pt}}%
  {\end{list}}

\newcolumntype{j}[1]{>{\centering\arraybackslash\hspace{0pt}}p{#1}}
\newcolumntype{k}[1]{>{\arraybackslash\hspace{0pt}}p{#1}}
\newcolumntype{C}[1]{>{\centering\arraybackslash}m{#1}}

\definecolor{codebg}{rgb}{0.97, 0.97, 0.98}
\definecolor{codeframe}{rgb}{0.85, 0.85, 0.88}
\definecolor{codegray}{rgb}{0.5, 0.5, 0.5}
\definecolor{codeblue}{rgb}{0.1, 0.35, 0.65}

\lstdefinestyle{prettyasm}{
  language=[x86masm]Assembler,
  basicstyle=\ttfamily\small,
  keywordstyle=\color{codeblue}\bfseries,
  numbers=left,
  numberstyle=\tiny\color{codegray},
  numbersep=8pt,
  frame=single,
  framerule=0.6pt,
  rulecolor=\color{codeframe},
  backgroundcolor=\color{codebg},
  xleftmargin=1.8em,
  xrightmargin=0.5em,
  framexleftmargin=1.5em,
  breaklines=true,
  tabsize=2,
  showstringspaces=false
}

\lstdefinelanguage[AT&T]{Assembler}{
    alsoletter={\%,\$,.},
    morekeywords={.global, .text, .data, .ascii, .word, .long, .quad, .byte, .rept, .endr},
    morekeywords=[2]{ret, call, dec, test, cmp, jnz, jne, jz, jmp, sub, push, pop, lfence, mov},
    morekeywords=[3]{L, fn, loop, leaf, f1, f2, f3, f30, fD, rebuild_frames, copy_frame, done, bailout_stub, resume_point},
    morecomment=[l]{\#},
    morecomment=[l]{//},
    morecomment=[s]{/*}{*/},
    morestring=[b]"
}

\lstdefinestyle{gasstyle}{
    language=[AT&T]Assembler,
    basicstyle=\ttfamily\scriptsize,
    numbers=left,
    numberstyle=\tiny,
    numbersep=5pt,
    xleftmargin=1.5em,
    keywordstyle=\color{codeblue}\bfseries,      % Directives
    keywordstyle=[2]\color{darkgray}\bfseries,   % Opcodes
    keywordstyle=[3]\color{teal}\bfseries,
    commentstyle=\color{gray}\itshape,           % Italicized comments
    stringstyle=\color{purple},
    breaklines=true,
}

\usepackage{tikz}

\usepackage{framed}
\definecolor{formalshade}{rgb}{0.95,0.95,0.97}
\definecolor{darkblue}{rgb}{0.14,0.22,0.52}
\newenvironment{observationbox}{%
  \MakeFramed{\advance\hsize-\width\FrameRestore}}%
  {\endMakeFramed}
\newcounter{observation}
\newcommand{\observation}[2]{%
  \par\refstepcounter{observation}%
  \begin{observationbox}%
    \noindent\textbf{Observation~\theobservation: #1.} #2%
  \end{observationbox}}

\newcommand{\cetshstk}{SHSTK\xspace}

\newcommand{\shstk}{shadow stack\xspace}

\newcommand{\shstksentence}{Shadow stack\xspace}

\newcommand{\msrom}{MSROM\xspace}

\newcommand{\leelatt}{\texttt{leela}\xspace}
\newcommand{\deepsjtt}{\texttt{deepsjeng}\xspace}
\newcommand{\omnetpptt}{\texttt{omnetpp}\xspace}
\newcommand{\xalantt}{\texttt{xalancbmk}\xspace}

\newcommand{\leelaAMD}{11.6\%\space}

\newcommand{\speedometerRegressionAMD}{3.65\%\space}
\newcommand{\speedometerRegressionIntel}{1.43\%\space}

\begin{document}
%-------------------------------------------------------------------------------

\title{CET Shadow Stacks Demystified}

\author{\IEEEauthorblockN{Anand Balaji\IEEEauthorrefmark{1}\IEEEauthorrefmark{3},
Abhishek Sharma\IEEEauthorrefmark{1},
Taehyun Noh\IEEEauthorrefmark{1},\\
Zachary Yedidia\IEEEauthorrefmark{2},
Hovav Shacham\IEEEauthorrefmark{3},
Shravan Narayan\IEEEauthorrefmark{1}}
\IEEEauthorblockA{\IEEEauthorrefmark{1}UT Austin \quad
\IEEEauthorrefmark{2}Stanford University \quad
\IEEEauthorrefmark{3}UCSD}}

\maketitle

\IEEEpeerreviewmaketitle

\begin{abstract}
  Hardware Shadow Stacks were supposed to provide robust protection against return-oriented programming at lower overhead than software-only mitigations.
  Intel and AMD CPUs have supported Hardware shadow stacks since 2020, as part of the Control-Flow Enforcement Technology.
  Six years later, no operating system (and no mainstream Linux distribution) enables shadow stacks by default in userspace; those who tried have run into unexpected obstacles.
  Why?

  We show that, far from being trivial to enable in software, shadow stacks require significant software support, with design trade-offs that affect usability and backwards compatibility.
  Responsibility for enabling shadow stack spans many system components, whose developers all have veto power.

  We also find that, despite being implemented in hardware, shadow stacks do not always have ``minimal performance impact.''
  Shadow stacks slow the SPECspeed integer suite by 1--2\% and 4--6\% (geomean) across multiple generations of Intel and AMD CPUs respectively, with some benchmarks slowed by more than 10\%.
  We attribute the overhead differences to micro\-architectural implementation choices made by Intel and AMD.
  Along the way, we identify an apparent erratum in Zen~4 cores when shadow stacks are enabled that contributes to high overheads.

  The news is not all bad.
  We show that shadow stacks can scale to support even the most complex software systems, by implementing support for shadow stacks in the Firefox browser, including its JavaScript just-in-time compiler.
  Our modified version of Firefox is the first browser that passes its full test suite with CET shadow stacks enabled.
  We successfully upstreamed these patches to Firefox.

\end{abstract}

\section{Introduction}
\label{sec:intro}

Hardware Shadow Stacks were supposed to provide robust protection against return-oriented programming (ROP) at lower overhead than software-only mitigations.
Intel and AMD CPUs have supported Hardware shadow stacks since 2020, as part of the Control-Flow Enforcement Technology (CET).
Six years later, no operating system (and no mainstream Linux distribution) enables shadow stacks by default in userspace; those who tried have run into unexpected obstacles.
Why?

Let's back up.
ROP is an exploit technique in which an attacker leverages control of the program stack to induce arbitrary behavior, without injecting and running new code~\cite{rop:tissec12}.
The best way to mitigate ROP is to enforce control-flow integrity, or CFI~\cite{cfi}: to add checks before indirect control-flow transfers (including returns) that ensure that the transfer target is allowed by CFI policy.
For so-called backward-edge CFI, i.e., for the protection of function returns, the CFI policy can be \emph{static}, with the set of valid targets depending only on the program source, or \emph{dynamic}, with the set of valid targets depending also on the execution context.\footnote{%
  To mitigate control-flow hijacking attacks, CFI must be enforced on the forward edge (indirect calls) as well as on the backward edge.
  Forward-edge CFI adoption has already been successful by many metrics (\S\ref{sec:background}).
} Unfortunately, backward-edge CFI enforcing \emph{any} static policy can be bypassed using techniques called control-flow bending~\cite{control-flow-bending}.
And the natural dynamic policy, which compares the return address to a second copy kept in a protected region of memory called the \emph{shadow stack}, is too slow when implemented without special hardware support~\cite{shadow-stacks-sok}.

In 2016, Intel began circulating a draft specification of CET~\cite{cet-draft:16}, which provides an implementation of hardware shadow stacks (\cetshstk) in support of backward-edge CFI.\footnote{%
  Intel CET also includes hardware support for forward-edge CFI, called indirect-branch tracking (IBT).
  AMD has implemented SHSTK but \emph{not} IBT.
} The specification was later amended~\cite{intel-cet,cet-security-analysis} to also provide transient-execution guarantees.
CET-supporting hardware was released by Intel in 2020 starting with its 11th~Gen Tiger Lake CPUs~\cite{intel-cet-tigerlake}, followed shortly after by AMD starting with its Zen~3 CPUs~\cite{amd-pro-security, amd-apm-vol2, windows-hw-shstk-blog}.
The AArch64 and RISC-V instruction-set specifications have been updated with equivalent features~\cite{arm-gcs, riscv-cfi-shadowstack, arm-pac-bti} to be implemented in future processors.

Six years after \cetshstk was first shipped, a large fraction of consumer hardware now supports the feature.
Yet most modern operating systems either do not ship \cetshstk support, or do not enable \cetshstk by default in userspace, as illustrated in Table~\ref{table:cet-status}.
Even Windows, the one major OS that ships \cetshstk in userspace, enables shadow stacks only for applications that explicitly opt in, something no major browser fully does---not even Edge, Microsoft's own Chrome derivative.
Edge's JavaScript engine still lacks support, blocked by the Windows kernel exposing an insufficient ABI surface~\cite{chromium-cet-shadow-stack}.

\para{Our work}
We investigate why \cetshstk, a defense shipped over six years ago in hardware, is
still not enabled by default in software.
In particular, we explore every layer in the stack---from software design and
application compatibility to hardware performance.

While CET offers protections for both forward and backward edges, we focus on the backward-edge \shstk protections.
This is because \cetshstk{}'s design has taken great care to move all difficult parts of \shstk enforcement to the hardware---enforcement that software cannot do both efficiently and securely~\cite{shadow-stacks-sok}.\footnote{%
  Indeed, \cetshstk has been hailed as an example of how ``hardware is the new software''~\cite{hw-is-the-new-sw} because it implements a complex mechanism for which software was formerly responsible..}
This includes managing an isolated region for the \shstk, populating the \shstk on call instructions and checking values on return
instructions without time-of-check time-of-use conditions~\cite{dang2015performance}, and supporting multi-threaded programs~\cite{cet-security-analysis}.

\begin{table}[!t]
\footnotesize
\centering
\begin{tabular}{|p{2.4cm}|j{2.3cm}|j{2.6cm}|}
\hline
\textbf{OS/Distro} & \textbf{Userspace SHSTK status} & \textbf{SHSTK deployment bottleneck} \\
\hline
\textbf{Debian 13} & \cellcolor{red!30} Kernel support, disabled by distro & Glibc built without enablement \\
\hline
\textbf{Ubuntu 26.04}\par
\textbf{Fedora 44}\par
\textbf{Arch Linux 2026.09} & \cellcolor{orange!30} Partial support (Off by default) & Loader policy, application compat. \\
\hline
\textbf{Alpine 3.24} & \cellcolor{red!30} Not supported & musl libc lacks runtime support \\
\hline
\textbf{OpenBSD 7.9} & \cellcolor{red!30} Not supported & Kernel lacks support \\
\hline
\textbf{FreeBSD 15.0} & \cellcolor{red!30} Not supported & Kernel lacks support \\
\hline
\textbf{Windows 11} & \cellcolor{yellow!30} Partial support, selectively enabled & Application compat., userspace ABI support \\
\hline
\end{tabular}
\caption{\textbf{\cetshstk status across different OSes/distros at the time
of writing.} A number of OSes support \cetshstk, but in reality it is rarely
deployed in practice. Common blockers include lack of kernel/library support,
insufficient ABIs, and a lack of application support.}
\label{table:cet-status}
\end{table}

Our investigation broadly led to four observations, which we summarize below.

\begin{enumerate}[wide]

\item \textit{\cetshstk runtime support is complex and requires making difficult trade-offs that affect real-world adoption (\S\ref{sec:deployment}, \S\ref{sec:implementation}): }
We found that while hardware vendors implement \cetshstk according to a specification, nothing of the sort exists for its software implementation.
This has led to implementers making a number of design decisions in this space, each of which has different trade-offs in practice.
Linux's design decisions lead to the responsibility of implementation being distributed across a number of components, and lack a coherent solution for backwards compatibility.
Windows' design has allowed it to be enabled for certain applications, but lacks sufficient userspace ABI support for more complex applications.

\item \textit{No OS enables \cetshstk by default for userspace software (\S\ref{sec:adoption}): } 
This is because \cetshstk's runtime requires support from multiple parties---the OS kernel and loader, the platform's libc, compiler toolchains, and for platforms like Linux, the distribution's packaging.
Any of these stakeholders effectively has a veto over enabling support---and we see this veto exercised in practice.
For instance, Alpine Linux is bottlenecked on musl libc's lack of support, due to the additional complexity needed to support \cetshstk in userspace.

\item \textit{While \cetshstk is generally fast, performance is inconsistent across vendors and chip generations (\S\ref{sec:performance}): }
In particular, we find that Intel's implementation of \cetshstk is fast, imposing very low overheads (around 1--2\%) while AMD's \cetshstk implementation has performance cliffs of up to \leelaAMD on specific programs on SPEC. 
While generally fast enough to enable \cetshstk in applications, these overheads indicate a gap in our current understanding of \cetshstk performance~\cite{cet-security-analysis},
that can make it challenging to enable \shstk by default.
To help address this gap, we analyze Intel's and AMD's \shstk implementations to understand the sources of these performance differences.

\item \textit{\cetshstk's hardware design is flexible enough to support very complex software (\S\ref{sec:applications}): } 
We arrived at this conclusion by re-architecting the Firefox browser, in particular its JavaScript engine, to be fully compatible with \cetshstk on the Linux operating system, passing all feature tests.
To our knowledge, this is a first for any browser on any OS, and we have also successfully upstreamed our changes back to Firefox~\cite{ff-patches-anonymized}. We outline the full set of changes we needed to make for this, demonstrating that \cetshstk's hardware design is compatible with even the most complex software.

\end{enumerate}

\medskip\noindent
Our analysis reveals that the common perceptions around \shstk do not
fully reflect reality.
Our aim in this paper is (1) to inform and hopefully prompt a wider coordination effort to enable \cetshstk by default in all OSes among the various software stakeholders, and (2) to highlight the challenges of software integration faced by hardware security designs both for \shstk designs on other platforms like ARM and RISC-V, as well as other upcoming hardware security features such as memory tagging~\cite{arm-mte, riscv-mte, intel-chktag}.

\section{Background \& Related Work}
\label{sec:background}
In this section, we briefly outline the different components and security guarantees of Control-Flow Enforcement Technology (CET) and closely related work.
CET consists of two components---a
hardware shadow stack (SHSTK) used to prevent control-flow hijacking on the
backward edge, and Indirect Branch Tracking (IBT), used to protect forward-edge
control flow.

\para{CET Shadow Stack (SHSTK)}
\cetshstk protects the integrity of return addresses by placing them on a separate ``\shstk'' that is
distinct from the normal stack. \texttt{call}
instructions push a return address to both the normal stack and the \shstk.
\texttt{ret} instructions pop from both stacks, and raise a fault that
gets delivered to the application as a fatal signal if the two popped addresses
don't match.

The separate \shstk is allocated by the kernel and marked as \shstk
memory using new page-level metadata added by CPUs, stored in the page table.
These pages permit loads to them, but prevent ordinary stores from modifying their contents.
A pointer to this \shstk allocation is held in a privileged register called the \shstk pointer (SSP), along with the bits that enable the feature.
This ensures a thread cannot corrupt this pointer or turn \shstk{s} on or off without the kernel's cooperation.

Applications that need to observe or modify the \shstk state, for
instance, when unwinding the main stack due to a C++
exception or a \texttt{longjmp} call, use two new \cetshstk instructions:
\texttt{rdssp} to read the SSP, and \texttt{incssp} to discard entries by
advancing it. 
Applications that need to switch between \shstk{}s, e.g., applications that use coroutines or separate signal-handling stacks, use two new \cetshstk instructions---\texttt{saveprevssp} and \texttt{rstorssp}.
These instructions save and restore the SSP to memory respectively along with a ``restore token'' that the hardware validates, ensuring that \shstk switches only occur between \shstk allocations that were properly suspended.

Finally, writes to \shstk{}s can be performed with the use of an instruction \texttt{wrss}.
This instruction is not enabled by default, cannot be toggled from userspace, and serves as an escape hatch which weakens security guarantees.
In practice, the glibc loader on Linux locks the \texttt{wrss} feature in its strict mode, and can only be enabled via \texttt{ptrace}, primarily meant for debugging and introspection.

Windows, in contrast, chooses not to expose this instruction to userspace at all.

\para{CET Indirect Branch Tracking (IBT)}
While our focus in this paper is backward-edge CFI, we nevertheless briefly summarize the IBT feature.

Forward-edge CFI has multiple efficient software-based implementations that are
used in production; Windows has enabled Control-Flow Guard~\cite{windows-cfg}
(an implementation of CFI) by default on system utilities; the Linux kernel
has enabled forward-edge CFI via FineIBT~\cite{fineibt} (a mix of software
CFI and hardware assistance) throughout kernel-space, including in the
JIT-compiled code emitted by the kernel's eBPF compiler~\cite{linux-kernel-ibt,
linux-fineibt, linux-cfi-bpf}; and the Android kernel utilizes software
forward-edge CFI provided by the LLVM compiler toolchain~\cite{android-cfi,
android-kernel-config}.
CET's IBT feature complements these software implementations with hardware enforcement to further reduce performance overhead and simplify enforcement.
IBT, however, is currently only implemented on Intel CPUs and not on AMD CPUs, and
neither the Windows nor Linux kernels have support for IBT in userspace.

IBT is implemented by enforcing that the target of all indirect calls/jumps be
an \texttt{endbr64} instruction; if this requirement is not met, the CPU raises
a fault. For compatibility, \texttt{endbr64} executes as a \texttt{nop} when IBT
is disabled or not supported by the CPU.

IBT is coarse-grained, and marks every valid target the same way, so an indirect branch may
target any \texttt{endbr64} in the address space.
While this offers little security by itself~\cite{control-flow-bending}, it can be used alongside software label checks~\cite{fineibt} to provide both fast enforcement and fine-grained protection.

\para{Software Shadow Stacks}
Software \shstk{}s were introduced by Abadi et. al~\cite{cfi}, but
implementations have been proven to be difficult to make both performant and secure.
The lack of a dedicated hardware-enforced memory region has resulted
in most implementations ultimately either using best-effort mechanisms
to protect the \shstk such as randomizing its location~\cite{cpi-2014,
lu2015aslr}, or relying on the kernel to provide a slow-but-safe \shstk
implementation~\cite{stackghost}.

Although the former approach has seen some use in the Android
kernel~\cite{android-scs, android-gki-defconfig}, it is not a strong
defense~\cite{evans2015missing}; and the latter approach, even when accelerated
using page protections or hardware such as Intel MPK, can impose overheads in
excess of $60\%$ on programs~\cite{shadow-stacks-sok}.

\para{ARM Backward Edge Mitigations}
While x86 developed \cetshstk, ARM took a different approach to backward-edge security called Pointer Authentication Codes~(PAC)~\cite{arm-pac}.
PAC provides instructions to (1) sign the return address with
a keyed MAC before the address is stored on the stack, and (2) check the
signature after the address is retrieved from the stack, preventing attacks that rely
on tampering with return addresses.
PAC's advantage over \cetshstk is that it does not require protected memory, and its simple design has meant that it is used in userspace applications on Apple devices~\cite{apple-pac-security-guide}, and in Windows on ARM64~\cite{windows-arm64-pac-chen, windows-arm64-pac-mcgarr}.
PAC's disadvantage is that it offers much weaker protections; it does not stop an attacker from overwriting the return address with a different one that was legitimately signed in an earlier frame, and this has led to a number of practical PAC bypasses~\cite{pac-bypass}.

More recently, ARM has also proposed hardware \shstk{}s via its
GCS extension~\cite{arm-gcs}. While GCS has not yet been shipped in hardware,
the benefits/costs of \cetshstk raised in this paper would also apply to GCS.

\para{Other CET \cetshstk studies}
Prior work on \shstk{s} has examined their different designs~\cite{shadow-stacks-sok}, studied the security of CET's \cetshstk~\cite{cet-security-analysis}, found bugs in CET's software runtime~\cite{bajo2026crashing}, and repurposed the \cetshstk hardware as an in-process memory isolation mechanism~\cite{xie2022cetis}.
In contrast, we assume \cetshstk's hardware design is fixed and the software runtime is bug-free; we focus on the challenges faced in \cetshstk adoption, and examine its performance across various hardware implementations.

\para{Adoption studies of other security mechanisms}
Setuid Demystified~\cite{chen2002setuid} examined the \texttt{setuid} family of
system calls that are used for access control in Unix, and found that they were
poorly documented and implemented differently across systems, leading to Linux,
Solaris, and FreeBSD having differing semantics.
Studies of memory tagging have looked at its
design~\cite{partap2022memory}, performance~\cite{noh2026arm, kostya-tagging}, and effectiveness~\cite{msrc-security-mte}.
Our work is in the spirit of these studies, looking at \cetshstk in detail.

\section{\cetshstk: Myths vs. Reality}
\label{sec:overview}

\cetshstk was designed to be a performant, self-contained hardware defense that could be used by any application to prevent ROP-style attacks.
While \cetshstk did indeed make great strides in meeting this ambitious goal, our analysis reveals that it has fallen short in specific ways.
We summarize these below, followed by a more detailed exposition of these points in the following sections.

\para{Myth} \textit{The hardware handles all the difficult parts of \shstk enforcement, requiring software to take only trivial steps to enable the feature.}

\para{Reality}
While Intel describes its CET features as having ``minimal development
overhead'' in its whitepaper describing CET~\cite{intel-cloud-security-whitepaper}, this does not appear to be true in practice.
\shstksentence{s} require significant software support that has to confront
complex design trade-offs that affect usability and
backwards-compatibility~(\S\ref{sec:deployment}).
Furthermore, the lack of a specification or reference implementation has led
to diverging implementations with inconsistent tradeoffs in different operating systems/distributions~(\S\ref{sec:implementation}).

\para{Myth} \textit{\cetshstk is easy to deploy; and easily scales to, and is universally compatible with, complex applications.}

\para{Reality}
In reference to CET, Intel claims that ``the technology is widely enabled
through ecosystem engagements across OSs, development tools and
runtimes''~\cite{intel-cloud-security-whitepaper}, but in reality this is only
partially true.
\cetshstk{s} require a significant amount of software support in various
layers of the software stack such as OS kernels, standard libraries of languages, and compilers to be usable.
While a lot of this support has been added to the software stack, there are still gaps.

Unfortunately, because of \cetshstk's software runtime requirements, each component of the software stack that must be modified to support \cetshstk can veto the enabling of \cetshstk for the entire system---by choosing not to implement or enable \cetshstk support at its layer of the stack.
We find that this veto has affected various adoption attempts across all OSes in practice (\S\ref{sec:adoption}).
Additionally, none of these platforms can easily claim universal support for
applications due to a variety of issues of compatibility.
As one example, no OS has been able to fully enable \cetshstk support in its web browsers---some of the most complex and security-sensitive applications in a modern OS.
We show that \cetshstk's hardware design is not the source of the issue by demonstrating the changes needed in Firefox to be fully \cetshstk-compatible~(\S\ref{sec:applications}).
We have upstreamed our changes to Firefox~\cite{ff-patches-anonymized}, making this the first browser on any OS to be fully compatible with \cetshstk.

\para{Myth} \textit{Because \cetshstk is enforced in hardware, it has negligible performance overhead.}

\para{Reality} To quote Intel, ``it takes deep hardware integration at the
foundation to deliver effective security features with minimal performance
impact''~\cite{intel-malware-editorial}.
While this statement is not inherently wrong, and Intel chips generally impose very low overheads to enable \shstk, it does mask some important caveats of \cetshstk's performance.
Our analysis~(\S\ref{sec:performance}) reveals that the claim of minimal performance impact is not actually true in all applications, and furthermore performance is not consistent across different chip vendors and chip generations.
Specifically, we see that AMD's \cetshstk
implementation suffers from significant performance cliffs in a number of
benchmarks, and that there are benchmarks where both Intel's and AMD's
implementations perform poorly.
We reverse engineer the causes of these slowdowns, and find the fundamental
differences between Intel and AMD's \cetshstk implementations in practice that
lead to differing performance characteristics.

\section{\cetshstk for Software Implementers}
\label{sec:deployment}

While \cetshstk has a well-defined hardware specification,
implementers of \cetshstk's software runtime don't have an equivalent reference to help make numerous important design decisions---decisions that affect deployability, backwards compatibility, and downstream adoption.

When we analyze the decisions made in practice by Linux and
Windows in \S\ref{sec:implementation}, we see that the choices contrast each
other in almost every scenario and many of these decisions have compromised \cetshstk's adoptability.

To show the full scope of the large design-space implementers have to consider, we next briefly enumerate a handful of the design decisions that have to be made.

\paraq{1. Who enables \cetshstk in applications}
This is an important decision---it also decides the entity responsible
for making sure the binary is \cetshstk-compatible, checking and making decisions on
dependencies, and finding a safe phase of application launch at which actual enablement can occur.
The possible entities that could enable \cetshstk include:
\begin{CompactItemize}
\item \textit{The application}:
While seemingly a logical choice, this presents a challenge---the application needs to enable \cetshstk in a function that never returns since the \shstk starts empty, and a return would trigger a runtime fault due to a mismatch.
\item \textit{The kernel}: the OS kernel could parse binary metadata prior to
executing an application, and enable \shstk{}s for supported apps.
However, the OS may not know the dependencies of the binary, making it hard to correctly identify ``supported apps''---and enablement on unsupported programs would result in crashes.
\item \textit{The loader}: the loader can accurately identify an application's dependencies, and choose to enable \shstk{}s if all dependencies are
compatible.
However, enablement responsibility then falls on the standard library
in addition to the kernel, and coordinating both aspects of support can be problematic in practice (\S\ref{sec:adoption}).
\end{CompactItemize}

\paraq{2. Who is allowed to map \shstk{}s}
This decides the entity that is responsible for actually allocating \shstk{} memory at runtime.
An implementation could decide to make \shstk{}s mappable by:
\begin{CompactItemize}
\item \textit{Only the kernel}: this would mean that \shstk{}s can only be allocated
for OS-defined execution contexts (processes, threads, etc.) and userspace cannot map its own \shstk{}s.
This reduces implementation complexity,
but complicated mechanisms used in language runtimes (e.g., stack switching) need to be updated to become OS-visible---resulting in both an engineering and performance cost.
\item \textit{Both the kernel and userspace}: this provides more flexibility,
and allows userspace to map \shstk{}s for its own contexts, but requires
exposing a \shstk mapping system interface to userspace.
\end{CompactItemize}

\paraq{3. At what granularity is \shstk protection enforced}
The hardware exposes \cetshstk as per-thread state; however, the OS could
choose to expose functionality to userspace as process-wide controls instead.
This is an important decision that affects compatibility mechanisms.
Concretely, \cetshstk state could be exposed as:
\begin{CompactItemize}
\item \textit{Per-thread state}: exposing the same state as the hardware keeps
software implementation simple, but results in compatibility questions for
multi-threaded environments.
\item \textit{Per-process state}: this requires more implementation complexity;
the OS must have a coherent way to maintain and update state across threads.
\end{CompactItemize}

\paraq{4. How do you deal with non-standard control flow}
Not all control-flow in programs follows the typical \texttt{call}-\texttt{ret}
pattern.
Standard libraries employ \texttt{setjmp} and \texttt{longjmp} to unwind the
stack; complex runtimes use mechanisms like on-stack replacement~\cite{d2018stack} to dynamically switch between different code execution engines, all requiring an interface to repair the \shstk.
This responsibility could be on:
\begin{CompactItemize}
\item \textit{The kernel}: this prevents userspace programs from corrupting
the \shstk, but results in complex runtimes not having an interface through
which they can manipulate the \shstk,
making it difficult to support other, non-standard unwinding mechanisms.
\item \textit{The kernel, with hints from the compiler}: compilers could be
used to tell the kernel about valid unwind targets that it may not know about;
however, this solution does not fully scale to complex dynamic runtimes.
\item \textit{Applications}: the kernel could expose low-level interfaces
through which applications can safely interact with the \shstk; this however
leaves implementation load in the hands of application developers.
\end{CompactItemize}

\paraq{5. How do you deal with \shstk exhaustion}
Some OSes have mechanisms to deal with stack exhaustion: examples include
supporting an alternate stack for signal handling, and reserving stack space for
signal handlers.
If a program runs out of \shstk space, it can no longer run---should
implementations have similar solutions for \shstk{}s?
An OS can choose to run signal handlers on:
\begin{CompactItemize}
\item \textit{The original \shstk}: this is the most straightforward solution,
but can cause issues---on \shstk exhaustion, signal handlers have no way to run.
\item \textit{An alternate \shstk}: this allows signal handlers to run even in the
case of \shstk exhaustion, but at the cost of a brand new implementation and
alternate \shstk semantics.
\item \textit{A reserved \shstk region}: this ensures the handler always has
room to run, but requires mechanisms to safely transfer to this \shstk region.
\end{CompactItemize}

\paraq{6. What is the policy for incompatible code}
Not all code can be made \shstk-compatible, and legacy pre-built binary blobs
are hard to modify. Implementations need a solution for dealing with these
binaries, particularly when attempting to dynamically load libraries.
When loading an incompatible library, an implementation can choose to:
\begin{CompactItemize}
\item \textit{Reject the load}: this ensures the process remains secure, but can
break compatibility if the process cannot function without the library.
\item \textit{Disable \shstk{}s}: what this means depends on whether \cetshstk
is exposed as a per-thread or process-wide policy; a process-wide off switch
works better here, and switching \shstk{}s off for just the running thread can
result in compatibility issues.
\item \textit{Relax enforcement for the library}: this can work by implementing
a mechanism to enforce less-strict \shstk guarantees on the incompatible
libraries---for example by making sure a return target is anywhere on the \shstk
instead of precisely at the top.
\item \textit{Always allow loads, keep \cetshstk on}: this is an option
generally better left for applications to opt into, if they are sure libraries
marked incompatible would not actually produce \shstk mismatches.
\end{CompactItemize}

\paraq{7. Can \cetshstk protections be changed after startup}
Some processes may want to opt-in to \cetshstk protections at runtime---for instance, based on a runtime policy. Should this be allowed, and how can this be made safe?
An implementation can choose to:
\begin{CompactItemize}
\item \textit{Expose a locking interface}: this allows settings to be fully
flexible at startup, but immutable after a point in the process where it decides
to actually enforce protections.
\item \textit{Allow tightening protections}: implementations can choose to
allow one-way transitions; for instance from compatibility mode to strict mode,
allowing processes with compatibility issues to dynamically opt-in.
\end{CompactItemize}

\section{\cetshstk: Linux vs. Windows}
\label{sec:implementation}

Having laid out a number of the important design axes, we now show where Linux and Windows
landed across them.
If there was a single obvious way to implement \cetshstk support in software, we
would expect these two well-developed operating systems to converge on it.
However, we observe that they choose to make different decisions on almost every
axis, and each of these decisions has differing tradeoffs.
The result of this is that neither of these implementations is universally
deployable in practice.

\observation{\shstksentence enablement}{The Windows kernel is
responsible for enabling shadow stacks for an opted-in binary. Linux defers the
decision to the loader, leaving distros that do not ship \shstk-compatible C
libraries without support.}

\textbf{On Linux: }
Linux initially proposed that \shstk{}s would be automatically enabled
by the kernel, when executing binaries with an ELF property note
set~\cite{cet-init-patch-p1}, used to denote that the binary is
\shstk-compatible.
However, this decision ended up being deferred to userspace, with the kernel
responsible only for mechanism, not enablement~\cite{cet-linux-kernel}.
The standard library's link loader is instead responsible for parsing an ELF's
properties and making sure it is compatible.

This means that distros such as Alpine that use the musl C standard library---a library that does not implement \shstk{}s---cannot enable \cetshstk, even when running
fully compatible binaries with kernel and hardware support (\S\ref{sec:adoption}).
In contrast, distros that use the GNU standard C library (glibc)---a library that implements \cetshstk support---can enable it.
However, even glibc's enablement comes with caveats as the support is controlled by a tunable---a glibc setting read from an environment variable on startup---which is disabled by default on
most distros~\cite{glibc-startup}.

\textbf{On Windows: }
Windows chose to perform enabling of \shstk in the kernel, allowing applications to
opt in either by compiling applications
with the \texttt{/CETCOMPAT} linker flag~\cite{windows-cetcompat} or by
dynamically enabling it when spawning a process using \texttt{CreateProcess}.
 
\observation{Compatibility mode}{Linux's choice to use per-thread \shstk enablement has resulted in the inability of applications to easily disable \shstk process-wide, compromising Linux's compatibility mode for multithreaded programs. Windows overcomes this by adopting a process-wide policy, which relaxes enforcement for incompatible code. }

\textbf{On Linux: }
Linux chooses to expose the same interface as the hardware---making enablement a
per-thread decision.
Linux also allows inheriting of enablement state on \texttt{clone}---so if the
parent thread has \shstk enabled, so do all of its children.
Linux's design introduces two challenges for applications.
First, enabling \shstk{}s after startup in a multithreaded environment
is not a secure pattern as there is no way to
turn \shstk{}s on for the entire process---this pattern only allows the calling thread to be protected.
Second, the compatibility story is awkward---specifically when attempting to
\texttt{dlopen} an incompatible library in a multi-threaded environment; we explain this in detail next.

Glibc implements two compatibility modes for \texttt{dlopen}ing
incompatible libraries.
The first is a strict mode
that rejects an incompatible \texttt{dlopen}, and does
not enable \cetshstk for a process if it has any incompatible dependencies.
Glibc also has a runtime force-enable override
(through a tunable),
which enables
\shstk{}s regardless of whether the binary or its dependencies are marked
\cetshstk-compatible.
The second mode, permissive mode,
attempts to solve
compatibility issues by allowing incompatible \texttt{dlopen}s while disabling
\shstk{}s for the running thread.

While this works fine for single-threaded programs, multi-threaded programs present a dilemma.
If \shstk{}s were to be turned off for the running thread alone, the loaded library would still be visible to the rest of the threads in the process; ideally, \shstk{}s could be disabled for the process, but Linux does not support this.
Glibc's compatibility mode chose to address this by rejecting an incompatible \texttt{dlopen} in a multithreaded application~\cite{glibc-dlopen-multithread}.
But this ``compatibility'' solution causes issues in practice---a number of programs have no way to recover from a failed \texttt{dlopen} (discussed in \S\ref{sec:adoption}).

\textbf{On Windows: }
Windows, in contrast, chooses to expose \shstk{}s as a process mitigation
instead of as a per-thread mitigation.
Although the hardware state is still per-thread, similar to Linux, the policy
decisions made are applied throughout the process, and there is no interface
exposed to userspace allowing it to change per-thread \cetshstk state.
This allows Windows to handle incompatible code without disabling the \shstk. 

Windows by default uses a compatibility mode in which enforcement of \shstk violations
depends on where it originated.
If the mismatch is from a module or dynamically generated code explicitly marked as
compatible, the mismatch is fatal.
Otherwise, if it is from an incompatible module, the kernel pops entries off
the \shstk until it finds one matching the return address, and crashes the process if it is
unable to find a match~\cite{windows-shstk-walk-chen}.
To support this, the kernel maintains ranges of \cetshstk-compatible addresses
within a process that it consults when a \cetshstk fault is raised by the
hardware~\cite{windows-cet-addr-range}.

While this works for many libraries, this is not a universal solution---esoteric libraries that do not use traditional paired \texttt{call}-\texttt{ret} sequences will fault.
Windows also offers a strict mode that raises a fault on every
\cetshstk mismatch, and a policy that blocks loading of incompatible
binaries~\cite{windows-shstk-policy}.

\observation{Green thread support}{Linux allows userspace to map its own
\shstk{}s for green-threads (e.g., co-routines), while Windows allocates \shstk{}s only for OS-recognized threads. This means  Windows applications with green~threads have to be significantly modified to fit in Windows' (mostly unused) Fibers API to make their threads OS-visible and retain functionality.}

\textbf{On Linux: }
Linux chose to expose a system call \texttt{map\_shadow\_stack} to allow
userspace programs to allocate \shstk pages~\cite{linux-map-shstk} flexibly and according to their needs, including for green threads (demonstrated in \S\ref{sec:applications}).

However, arriving at this clean design required iteration and rewrites of parts of the kernel.
For example, Linux's initial implementation  allocated \shstk{}s as normal pages, before they were marked as \shstk pages (using the \texttt{PROT\_SHADOW\_STACK} flag)---this exposed a window in which the pages were writeable which can compromise security~\cite{cet-linux-kernel}.
Picking a metadata format for \shstk pages was also a challenge: hardware chose to mark them with the read-only and dirty PTE bits, but this combination was already used to denote
existing write-protected dirty pages (e.g., copy-on-write pages) in Linux.
Linux thus had to move to tracking dirty pages using a bit in software,
and generate PTE bits only when the page becomes writeable (and thus is not a page used for \shstk{s}).

In addition to green threads, the Linux kernel also implements transparent support for
OS threads, ensuring they automatically receive a fresh \shstk{} on startup.
Forked children obtain a lazily copied \shstk from the parent, and unlike other
forked pages which use traditional copy-on-write mechanisms, \shstk pages also
fault on any \shstk access to the page, including the read performed
by the \texttt{ret} instruction, to ensure each fork could run independently.
Additionally, \texttt{vfork}---which creates a child process that temporarily
shares the parent's memory, for fork-exec sequences---is
supported~\cite{glibc-vfork}\footnote{
Glibc uses a clever trick to ensure that the \texttt{vfork} child cannot corrupt the parent's call stack using an illegal \texttt{ret}---it adds an extra \shstk entry prior to child execution to ensure the child's \shstk is deliberately mismatched~\cite{glibc-vfork-harden}.
}.

\textbf{On Windows: }
In contrast, Windows chooses to keep \shstk memory management fully hidden, instead of exposing a \cetshstk-mapping syscall.
This results in less implementation complexity, and keeps the mechanism centralized, but complicates support for green threads.

Windows creates new \shstk{}s when instantiating OS-defined execution contexts,
for both threads and Fibers.
Fibers were introduced by Windows in the 1990s to allow applications to schedule their own execution contexts and, in theory, provide faster context switches.
In practice, modern Windows applications don't use Fibers as they add little value and require non-trivial effort to adopt~\cite{chen-fibers, windows-fibers-magnifying}.

Aside from threads and Fibers, Windows offers applications no other direct way to create a new \shstk.
Thus applications that create/manage green threads (e.g., language runtimes like JavaScript, Python, and Go), now have to be migrated to use this legacy Fibers API to remain compatible with \cetshstk.
Even if they accepted this complexity, any lighter-weight context switches in this runtime, e.g., WebAssembly stack switching (which only switches stacks and not any thread context), now need to pay the cost of a full Fiber switch.

\observation{Stack Unwinding}{Both OSes allow \cetshstk-compatible \texttt{setjmp} and \texttt{longjmp}, although through completely different means. Linux has a highly-compatible hardware-enforced dynamic solution, while Windows has a static compiler-assisted solution---making it complex for runtimes that use JITs to dynamically conform to these constraints. }

\textbf{On Linux: }
Linux picks a model where stack unwinding is handled by
userspace without any kernel involvement.
To support this, Linux allows userspace to use \cetshstk manipulation instructions---\texttt{incssp} to unwind the \shstk and
\texttt{saveprevssp}/\texttt{rstorssp} to save/restore \cetshstk state.

Glibc uses these instructions to implement its stack unwinding
functionality, for example \texttt{setjmp} and \texttt{longjmp}.
On \texttt{setjmp}, glibc saves the \shstk pointer alongside other metadata in
\texttt{jmp\_buf}~\cite{glibc-setjmp},
and on \texttt{longjmp} it increments the \shstk
pointer using \texttt{incssp} if the
target is within the same \shstk.
\texttt{longjmp} also supports cross-\shstk
jumps by looking for a restore token on the stack,
then using a \texttt{rstorssp}-\texttt{saveprevssp}-\texttt{incssp} sequence to
unwind the \shstk~\cite{glibc-longjmp}.

Complex language runtimes, especially those with JITs, often require more sophisticated unwinding policies, but these can still use similar machinery to
manipulate the \shstk, and we show examples of this in \S\ref{sec:applications}.

\textbf{On Windows: }
Windows chooses to route unwinding paths through the kernel.
Functions such as \texttt{setjmp} and \texttt{longjmp} across
frames are implemented with the help of structured exception
handling~\cite{windows-structured-exceptions}---Windows' infrastructure for exceptions and signals that allows unwinding through the use of the system APIs \texttt{RtlRestoreContext} and \texttt{NtContinue}.

Additionally, when applications enable \shstk{s}, they are opted into \textit{EH Continuation metadata checks}---a Windows feature which requires that all exception unwind targets be checked. 
Specifically, Windows checks that exception unwind targets are either on the \shstk, or are listed as static metadata in the binary (called \texttt{EHCont}~\cite{windows-ehcont} - a whitelist of valid statically identified continuation targets emitted by the compiler).

While this works well for typical applications, more complex applications that use JITs require modifications.
They must
(1) be compiled with a specific compiler flag
which allows dynamic registration of unwind targets throughout the binary which weakens \cetshstk's security guarantees, and 
(2) perform this dynamic registration at runtime through a specific Windows
API~\cite{windows-dynamiccontinuationtargets}.

\observation{Alternate Signal Stacks}{Linux chooses not to use an alternate
signal \shstk, allowing it to have transparent signal handling, but this comes at the cost of shadow-stack exhaustion being a fatal error. Windows does not
support alternate exception stacks, and thus does not have to contend with this issue.}

\textbf{On Linux: }
Many processes in Linux create an alternate stack for signal handling, which
allows them to handle scenarios like stack overflow.
The most straightforward design, a fresh \shstk for each such alternate stack,
would lead to other compatibility issues.
Specifically, for applications using an alternate stack, the kernel would swap
the SSP to an alternate shadow stack on signal delivery.
If the application then attempts to \texttt{longjmp} out of the alternate \shstk
(which glibc supports), the original \shstk would not have a restore token in
the required location~\cite{linux-altshstk-issues}.

Linux avoids this problem by reusing the same \shstk instead of creating a new
one for the signal frame: it simply pushes a restore token onto the \shstk on
signal delivery and validates it on \texttt{sigreturn}, but lacks a mechanism to
recover from \shstk exhaustion.

\textbf{On Windows: }
Windows doesn't use an alternate stack for exceptions; it
chooses to dispatch them on the regular stack and thus escapes the design challenges Linux faces.

\observation{Runtime \shstk controls}{Both Linux and Windows have methods to
prevent loosening of \shstk permissions after they have been set: Linux has
per-thread features which can be locked, and Windows has a process-wide policy
that can only ever be tightened.}

\textbf{On Linux: }
Linux exposes a number of operations to userspace under the \texttt{arch\_prctl}
system call,
including per-thread features such as whether
\shstk is enabled and whether or not it is writeable (used as an escape hatch,
discussed in \S\ref{sec:background}).
Linux also supports the ability to lock specific features in place.
For instance, the ability to enable/disable \shstk{}s can be locked by
the loader on enabling \cetshstk for the process, and the ability to write to
\shstk{}s is disabled by default.
Linux only allows unlocking these features over \texttt{ptrace}, so a privileged
tracer process can unlock specific features of a tracee.

\textbf{On Windows: }
Windows applications, in contrast, cannot enable/disable \shstk{}s directly themselves.
They instead have the ability to query the current \cetshstk policy of the
process, and upgrade to a stricter version of it.
For instance, if a process were to be running in compatibility mode, it could
modify itself to run in strict mode, but can never revert to the original
state.

\section{\cetshstk Adoption in Linux}
\label{sec:adoption}

In July 2026, Fedora attempted to enable \shstk support for every userspace
application~\cite{fedora-global-shstk}.
On paper, this made sense---Fedora has \cetshstk support throughout its
software stack, with a compatible Linux kernel, glibc built with \shstk support,
compilers emitting the \cetshstk ELF note by default, and system packages being
marked as \shstk-compatible.
However, Fedora ended up having to delay their attempt from Fedora 45 to
46~\cite{phoronix-fedora-shstk}, primarily due to incompatibility issues with
Python packages.

We find that Fedora is not the only Linux distribution facing issues in
deploying \cetshstk, and in fact, no mainstream Linux distribution
currently ships with \shstk support by default.
To figure out why, we examine the issues blocking \cetshstk
support in each major Linux distribution, enumerate the discussions within
mailing lists and bug trackers discussing these issues, and point to the
primary reason blocking adoption in each of them.

\para{Ubuntu and Arch: Supported, but off-by-default}
Ubuntu and Arch have both shipped \cetshstk-compatible kernels since versions 24.04
and 2024.02.01 respectively, and glibc compiled with the \texttt{--enable-cet}
flag.
However, they choose not to enable \shstk{}s by default, and allow toggling
enablement with the help of an environment variable \texttt{GLIBC\_TUNABLES}.
This prevents incompatible applications and libraries from enabling the feature,
and is the most widely adopted solution today.
However, in practice, this means that applications either need a launcher/wrapper
program, or a user/administrator of the system to explicitly set the tunable to opt in to the
use of \shstk{}s.
This deters applications from actually using the feature, and the end result is that
\cetshstk is rarely used in practice.

\para{Fedora: Issues with application compatibility}
Fedora has shipped a fully \cetshstk-compatible software stack since Fedora
40 (2024), but the feature is off-by-default, similar to Ubuntu and Arch.
It is however the only major Linux distro currently aiming to change
that~\cite{fedora-global-shstk}.
In their attempts to enable \shstk, they uncovered a number of issues that block
\shstk adoption in applications.

A major issue Fedora ran into was enabling \shstk throughout the
Python ecosystem.
Python components like the interpreter and repository-managed packages can be
made \shstk-compatible simply by recompiling them.
However, Python's primary package distribution platform, PyPI, hosts packages either
as source distributions, built on installing the package, or as pre-built binary wheels.
The latter raises a compatibility issue as many of these packages do not
have source distributions or have unusual/complex build systems, making them
non-trivial to rebuild.

A solution proposed here was to globally use glibc's permissive
mode,
which disables \cetshstk when an
incompatible/unmarked library is \texttt{dlopen}ed.
However, Linux's \shstk ABI only exposes per-thread \shstk control, and
attempting to \texttt{dlopen} an incompatible library in a multi-threaded
process will fail, as there is no clean way to disable process-wide
\shstk{}s~\cite{glibc-dlopen-multithread}.

Fedora's proposed alternative---which was to add \texttt{-fcf-protection=return}
as a mandatory build flag for Python wheels---was rejected by the Python
maintainers~\cite{python-cet}.
Additionally, some packages are currently incompatible with \shstk,
for example \texttt{greenlet}~\cite{python-greenlet-incompat} which performs
stack switching, and PyTorch which uses pre-built CUDA/ROCm libraries that are
not marked \cetshstk-compatible~\cite{python-cet}.

\para{Debian: a failing test case}
Debian, starting with its Trixie release, claims to support \cetshstk
~\cite{debian-trixie-release-notes}; however, this is not true in practice.
Despite shipping with a supported Linux kernel (6.12) and build
flags, and a version of glibc with all of the required support for
\shstk{}s~\cite{glibc-setjmp, glibc-vfork, glibc-longjmp, glibc-startup,
glibc-tls}, Debian does not support \cetshstk as it does not compile glibc with
the required \texttt{--enable-cet} flag.

This lack of support is due to a single test
failing~\cite{debian-shstk-crash}--- a result of some hardware not reporting a
\shstk mismatch.
Other distributions such as Ubuntu~\cite{ubuntu-shstk-crash} mark this test
as an expected failure, but in Debian it has meant that despite having kernel
and library support since Trixie's release, \shstk{}s remain disabled in its
standard libraries.

\para{Alpine: no C library support}
Alpine discussed adding \cetshstk support in 2023~\cite{alpine-internal-cet}, but
has not yet been able to proceed because its platform libc, musl, does not support
\cetshstk~\cite{alpine-musl-cet}.
Unlike Debian, this is not a configuration issue---the runtime support simply
does not currently exist.

In musl, the lack of \cetshstk support is not a matter of
engineering effort, but rather of musl's design philosophy.
Musl's maintainers have stated that \shstk support is a non-starter if it breaks
existing interface contracts~\cite{musl-shstk-riscv-plans}.
In comparison, glibc has chosen to make certain sacrifices, such as the lack
of an ability to recover from \shstk exhaustion and no graceful way to handle
\texttt{dlopen}ing an incompatible library, which musl's developers
oppose~\cite{musl-shstk-api-contracts, musl-shstk-riscv-contracts}.
Additionally, musl maintainers see shadow stacks as providing low
hardening value relative to their cost and complexity, while functions like
\texttt{system} exist~\cite{musl-shstk-riscv-plans, musl-shstk-cost-benefit}.
They indicated they would, however, consider a non-breaking, non-invasive implementation
reasonable to pursue~\cite{musl-shstk-cost-benefit}.

\section{Making Firefox \cetshstk-Compatible}
\label{sec:applications}

We now take a closer look at the final veto in the \cetshstk deployment chain: the application itself.
We use the Firefox browser as a case study on the compatibility issues that arise when enabling \cetshstk in a complex application.
We show how Firefox's JavaScript Engine (SpiderMonkey)---the primary source of compatibility issues---can be re-architected to use \cetshstk's hardware
primitives and Linux's userspace ABI, to resolve the incompatibilities.

To our knowledge, our work is the first time a web-browser has been modified to be fully compatible with \cetshstk, without compromising any existing browser feature.

\para{Browser \cetshstk support today}
Web-browsers like Chrome, Edge and Firefox today have enabled \cetshstk but only for processes that do not use their JavaScript (JS) Engine's JIT compiler, i.e., for non-renderer processes~\cite{chrome-cet}\footnote{This has been shipped only on Windows so far.}.
This is because these JIT compilers rely on manipulating return addresses on the stack for various optimizations---something no longer possible with \cetshstk enabled.

While enabling \cetshstk on non-renderer processes is a good start, given that the browser's renderer process is the main process exposed to untrusted web content, this limited deployment leaves a large security gap.

We note that Edge has an optional enhanced-security mode~\cite{edge-enhanced-security, edge-enhanced-security-cet} that enables \cetshstk in renderer processes, but this works by disabling the JS JIT and relying exclusively on a JS interpreter---a restriction that makes the browser $2\times$~\cite{mohabi, v8-sandbox-prisc} slower and slows down JavaScript execution by a factor of $3.5\times$--$7\times$~\cite{cacheir}.

Firefox also presents a unique challenge for \shstk enablement compared to the other browsers---it is the only browser to use the JS engine not just for websites, but also to implement significant portions of the
UI, including features such as the password manager, form autofill, browser bookmarks, and history.
Thus, the JS engine incompatibilities are a far more significant blocker.

\medskip\noindent
We now identify each feature in SpiderMonkey that is incompatible with \cetshstk and outline the changes needed.

\subsection{Exception handling}
JavaScript supports exception handling---when JS code \texttt{throw}s an exception, control is transferred
to the nearest enclosing \texttt{catch} block. % whose corresponding \texttt{try} block is active.
When such JS exceptions are thrown in JIT-compiled code, the JS engine proceeds in two steps: 
(1) first, it walks the stack to find the nearest JIT frame with an active \texttt{catch} handler, and then (2) it unwinds the stack by setting the stack pointer to the handler's frame and begins executing JIT-compiled JS handler code.

With \cetshstk enabled, however, the JIT must also remove \cetshstk entries corresponding to the unwound frames.
In principle, it could do this the same way that libgcc and libunwind (LLVM's built-in unwinder) support C++ exception handling~\cite{libgcc-cet-unwind, libunwind-cet-unwind}---which is to count the number of frames that must be discarded during the unwind, and pop that many \shstk entries with the \texttt{incssp} instruction.
In practice, this is complicated by the fact that SpiderMonkey sometimes creates ``fake'' custom frames on the native stack---frames that do not have a return address, but have data and a frame pointer.
Thus, the number of frames unwound may not correspond to the number of shadow stack entries that must be discarded.

\para{Our fix}
We modify the JS engine's unwinder to keep track of both a frame count and the current frame's shadow stack pointer while walking the native stack in search of an exception handler.
At each frame, the unwinder compares the value in the return address slot with the current shadow stack entry.
On a match, it increments the frame count, while on a mismatch it treats the frame as a ``fake'' frame and leaves the frame count unchanged.

Once the unwinder returns the target handler to the JIT along with the frame count, the JIT discards the appropriate number of shadow stack entries with the \texttt{incssp} instruction in addition to unwinding the native stack.

We note that our unwind approach, similar to native unwinding libraries, must also incorporate mitigations for CHOP-style attacks~\cite{chop}---confused deputy attacks on unwinders that circumvent protections of the hardware shadow stacks.
We leave a full study of the applicability of such mitigations to JIT unwinders to future work.

\subsection{JIT Bailout}
To execute JavaScript efficiently, modern engines employ a series of interpreters and JIT compilers organized in tiers.
The higher tiers utilize speculative optimizations---optimizations based on best-effort type-assignments for variables based on runtime data.
If these type-assignments turn out to be wrong, code-execution
can no longer continue in the optimizing tier and
must \textit{bail out}, resuming execution in a lower tier such as the interpreter\footnote{SpiderMonkey bails out to its Baseline Interpreter tier, an interpreter that is generated by its JIT compilation pipeline on startup. While distinct from its C++ interpreter, we refer to it as the interpreter for simplicity.}.

To perform a bailout, the JS engine first transforms the topmost stack frame (a frame originally created by the optimizing tier)
into stack frames the interpreter would have if it was executing the same program,
and then resumes execution in the interpreter.

The challenge, however, is that
a single frame in the optimizing tier may represent a sequence of inlined JavaScript calls, which the transformation would replace
with multiple interpreter frames---one for each call.
These additional frames would have return addresses without \shstk entries (as they are not pushed by a \texttt{call}).

\para{Our fix}
Each frame created during the transformation has two parts: (1) stack data, and (2) the return address.
We leave the transformation's creation of stack data unmodified, but modify the creation of the return addresses in the new frames.
Specifically, rather than writing them directly with store operations, we use \texttt{call} instructions to push the return addresses onto both the native stack and the shadow stack.
However, for this to work, the \texttt{call} instructions must be located at the correct locations in the interpreter corresponding to the frames being created.

We thus modify the interpreter source to emit a \emph{bailout stub} right before each location a rebuilt frame may return to and resume execution.
A bailout stub contains one indirect call instruction and code to jump back to the frame transformation process and is emitted such that it is never executed during regular interpreter execution. 
The frame transformation code can now use the bailout stubs to push return addresses, and can now rebuild the transformed frames, oldest to newest.

\subsection{Debugger instrumentation}
Firefox ships with a full-fledged debugger that can pause, step through and
inspect a webpage's JavaScript code.
When the user attaches the debugger to a script by setting a breakpoint, the JS engine pauses execution and discards the existing JIT-compiled code for the script and recompiles it adding instrumentation after every JS statement boundary (to support features like single-stepping).
The newly instrumented code continues to use the existing stack frames to resume execution; however, to support this correctly, the JS  engine
needs to walk the native stack looking for return addresses into the discarded JIT code and rewrite them in place
to the corresponding return site in the recompiled JIT code.

With \cetshstk enabled, however, the return addresses on the shadow stack cannot be similarly overwritten.
Therefore, the next \texttt{ret} through a rewritten frame results in a shadow stack mismatch and raises a fault.

\para{Our fix}
At first glance this looks solvable with a combination of our earlier fixes---discard the stale shadow stack entries
as in exception handling, then rebuild the frames with the corrected return addresses as in bailout.
However, unlike these earlier cases, which only transform the top of the stack, the frames needing to be redirected
into instrumented JIT code can be arbitrarily deep in the stack, interleaved with frames that must remain unchanged.

The underlying constraint enforced by the \shstk is something we cannot safely get around---any return address that a \texttt{ret} will
consume must be pushed by a \texttt{call}.
So instead of rewriting the return address, we rely on code-patching---we delay discarding the original JIT-compiled code, and patch the return sites in this code to jump to the corresponding locations in the instrumented JITted code.
The return thus temporarily returns to the stale code, but immediately jumps into the instrumented code.

\subsection{Wasm Stack Switching}
\label{subsec:applications-stack-switching}
WebAssembly (Wasm) is a portable, low-level bytecode format that browsers support alongside JavaScript in their JIT compilers and runtime.
It is used as a compilation target when compiling code in C/C++, Rust, Go etc. to the web.
Wasm recently added support for the stack-switching proposal~\cite{wasm-stack-switching} to express typed continuations---allowing languages with coroutines, generators, and lightweight threads to be supported in Wasm.
The proposal extends Wasm with a first-class continuation type which represents a computation that can be
suspended---capturing its entire active call chain---and later resumed from the same point.

SpiderMonkey implements the stack-switching proposal by giving each continuation its own native stack,
so switching between continuations is a save and restore of the stack pointer followed by a jump to the resumption
point.
However, since the operating system by default allocates a single \shstk per thread, the return addresses pushed
by \texttt{call}s executing on different continuations are interleaved onto this common \shstk.

\para{Our fix}
We give each continuation its own \shstk using Linux's \texttt{map\_shadow\_stack} system call.
Thus, switching continuations now also executes a \texttt{rstorssp} / \texttt{saveprevssp} sequence to switch the
active shadow stack along with the native stack.
This approach is viable with Linux's current \cetshstk interface because of two restrictions in the stack-switching feature:
\begin{CompactItemize}
\item \para{Fixed-size stacks} SpiderMonkey's continuation stacks never grow or move after allocation, so
their shadow stacks can be allocated once and never need relocation.
\item \para{One-shot continuations} A suspended Wasm continuation can be resumed at most once. Its shadow stack
therefore never needs to be duplicated to re-execute the same saved call chain.
\end{CompactItemize}
Without either property, a shadow stack's contents would have to be copied into a second shadow stack, which
user mode cannot do and for which no OS interface exists.

As discussed in \S\ref{sec:implementation}, Windows does not provide an equivalent API for allocating
a new shadow stack from userspace.
A \cetshstk-compatible Wasm stack-switching implementation on Windows would instead have to
represent each continuation as a Fiber and leave all stack allocation and switching to the Fiber API.

\section{\cetshstk Performance in Practice}
\label{sec:performance}

\begin{figure*}[t]
  \centering
  \includegraphics[width=0.8\linewidth]{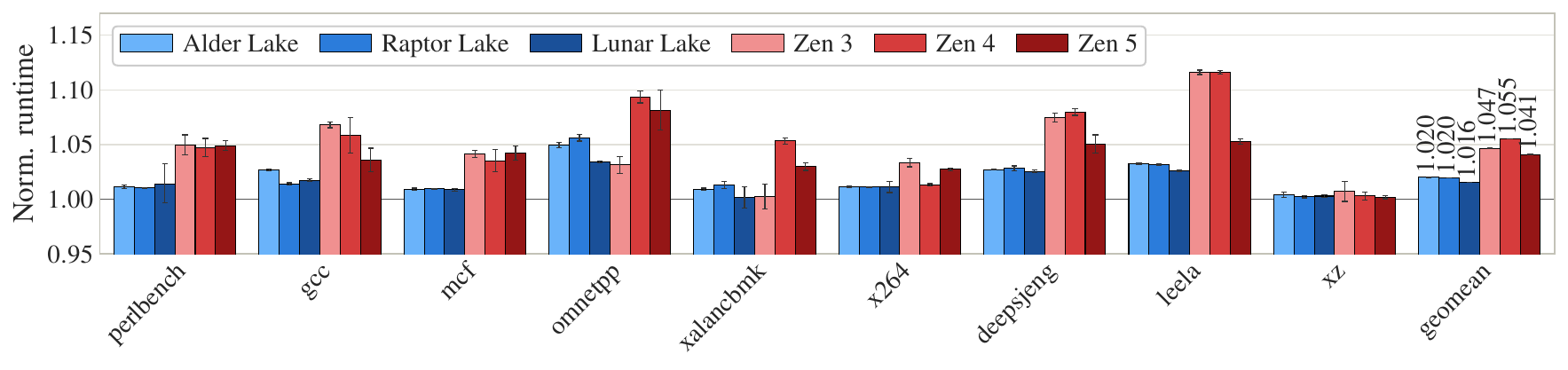}
  \caption{\textbf{CET SHSTK relative performance overhead on SPEC CPU 2017 intspeed benchmarks across multiple AMD and Intel processors.} SHSTK incurs higher overhead on AMD Zen series than Intel machines. Overall Intel's overhead is more consistent across these programs. Errors represent 95\% confidence interval using Fieller's theorem~\cite{rigorous-benchmark}. We also observe that Intel's E-core and P-core performance is similar, so we omit the former.}
  \label{fig:spec17-shstk}
\end{figure*}

We now describe the performance characteristics of \cetshstk on six x86\_64 processors across Intel and AMD. We present the overhead of \cetshstk on the SPEC benchmark suite in \Cref{fig:spec17-shstk} and our modified \cetshstk-compatible Firefox browser in \Cref{fig:firefox-shstk}.

We evaluate three Intel CPUs including Alder Lake, Raptor Lake and Lunar Lake, and three AMD CPUs from Zen 3 to Zen 5. Appendix~\ref{appendix:bench-setup} explains our SPEC and Firefox benchmark setup while, \Cref{tbl:eval-machines} lists processor models.

\begin{table}[t]
  \centering
  \setlength{\tabcolsep}{3pt}
  \begin{tabular}{l|c}
    \Xhline{0.8pt}
    \textbf{Processors} & \textbf{Speedometer Overhead} \\
    \Xhline{0.8pt}
    %\multicolumn{2}{|c|}{\textbf{Firefox SHSTK overhead}} \\
    Intel Lunar Lake & \makecell{1.43$\%$ $\pm$ 0.44$\%$} \\
    \hline
    AMD Zen 5      & \makecell{3.65$\%$ $\pm$ 0.27$\%$} \\
    \Xhline{0.8pt}
  \end{tabular}
  \caption{\textbf{SHSTK-enabled Firefox performance overhead on Speedometer 3.1 browser benchmark.} On both CPUs, the overheads are low enough to ship by default.}
  \label{fig:firefox-shstk}
\end{table}
\para{On SPEC CPU2017} \Cref{fig:spec17-shstk} shows the \cetshstk overhead on SPEC CPU2017 intspeed benchmark for Intel and AMD cores. The cost of \cetshstk on AMD is over twice what it costs on Intel: geomean 4.1\% to 5.5\% against 1.5\% to 2\% on SPEC CPU2017 intspeed. Individually, \leelatt, \deepsjtt and \omnetpptt on Zen can take about 10\% longer once \cetshstk is enabled.
Moreover, the overhead varies more across the AMD CPU generations than across the Intel CPUs.
We explain these details in the following subsections.

\para{On Firefox} We also measure \cetshstk's overhead in Firefox on the two newest CPUs in our lineup---Intel Lunar Lake and AMD Zen 5.
To do this, we evaluate our \cetshstk-compatible version of Firefox 160 using Speedometer 3.1~\cite{speedometer}, the industry standard browser performance benchmark.
The results are shown in \Cref{fig:firefox-shstk}.

We see that \cetshstk incurs an overhead of \speedometerRegressionIntel on Lunar Lake, and \speedometerRegressionAMD on Zen 5, mirroring the Intel-AMD performance gap on SPEC.
Considering the security benefit \cetshstk offers, we believe this overhead is low enough to allow enabling by default.

\medskip\noindent
The rest of this section explains the observed performance differences: how Intel and AMD implement \cetshstk (\S\ref{sec:shstk-uarch-overview}), and why AMD's overhead varies across generations and
programs (\S\ref{sec:spec-cpu-generation}).
While studying AMD's \cetshstk overhead, we also found a performance bug on Zen 4 which we have reported to AMD.

\subsection{The Two Ways to Build \cetshstk}
\label{sec:shstk-uarch-overview}

\setlength{\tabcolsep}{3pt}              % tight cell padding
\begin{table}[t]
  \centering
      \begin{tabular}{l|c|c|c|c}
      \Xhline{0.8pt}
      \textbf{\cetshstk off $\rightarrow$ on} & \textbf{Zen 3} & \textbf{Zen 4} & \textbf{Zen 5} & \textbf{Intel P-cores} \\ \Xhline{0.8pt}
      ops in \calli   & 2 $\rightarrow$ 7 & 2 $\rightarrow$ 6 & 2 $\rightarrow$ 6 & 2 $\rightarrow$ 4 \\

      ops in \reti & 2 $\rightarrow$ 9 & 2 $\rightarrow$ 8 & 1 $\rightarrow$ 8 & 1 $\rightarrow$ 4 \\

      \cline{2-5}
      MEM ops in \calli/\reti  & \multicolumn{4}{c}{1 $\rightarrow$ 2 stores for call, 1 $\rightarrow$ 2 loads for return} \\\cline{2-5}

      Source of ops & \multicolumn{3}{c|}{Decoder $\rightarrow$ \msrom} & Decoder \\ \Xhline{0.8pt}
    \end{tabular}
    \caption{\textbf{Op counts of the call and return.} \cetshstk on AMD Zen has larger overheads due to more added ops and the slower microcode ROM (\texttt{ex\_ret\_ucode\_ops}).
    Zen counts \texttt{ex\_ret\_ops} while Intel P-cores counts \texttt{uops\_retired.slots} on Alder/Raptor Lake and \texttt{uops\_dispatched.*} for Lunar Lake.}
    % Lunar Lake counter add the call adds one store and one ALU uop, the return one load, one ALU and one slow-class uop.}
  \label{tbl:uops}
\end{table}

Our evaluation shows that \cetshstk's performance on Intel and AMD is very different---indicating different underlying micro-architectural implementations.
To understand this, we studied PMU counters to see how the operation count~(ops)\footnote{Intel reports $\mu$ops and AMD macro-ops; we call both ``ops''.} changes when \cetshstk is enabled and present our data in \Cref{tbl:uops}.
We identify three effects stemming from the different implementations that lead to performance differences.

First, \Cref{tbl:uops} shows that Intel and AMD generate a very different number of extra ops on \calli and \reti when \cetshstk is enabled. Intel adds five ops~(one store, one load, and three integer ops); while AMD adds 10 to 12 ops~(one store, one load, and up to 10 integer ops). This directly leads to added execution pressure on the CPU.

Second, we observe that AMD's implementation makes \calli and \reti microcoded, \ie their ops come from the slower microcode sequencer ROM (\msrom) rather than from the fast decoders.
Worse, the op cache cannot hold those ops from \msrom~\cite{amd-opcache-patent}, so the \msrom runs again on every microcode instruction.

Third, the extra integer ops on both Intel and AMD don't execute at the maximum throughput supported by the integer execution ports, indicating dependencies or other constraints. We summarize our findings on this point and defer the details of the reverse engineering experiments to the Appendix~\ref{appendix:ubench}.
\begin{CompactItemize}
\item On Intel Alder/Raptor Lake, we find that some of \cetshstk's integer ops specifically require the ALU on port 1, limiting the ability to distribute the load over all 5 ALU execution ports~\cite{agner-uarch} that are available. We test this with a microbenchmark that saturates specific execution ports with instructions, and then runs a \calli/\reti pair. When saturating port 1 with \cetshstk on, we see 1 cycle of overhead compared to smaller overheads when saturating other ports, supporting our conclusion.

\item On AMD Zen 3, we find that there are dependencies/sequencer delays that prevent fully parallelizing \cetshstk's integer ops over the 4 ALUs. We test this with a microbenchmark that saturates all 4 ALUs with instructions, and then runs a \calli/\reti pair. Rather than seeing the 2.5 cycles we'd expect for 4 ALUs to run the 10 extra ops, we see delays of more than 5 cycles, supporting our conclusion.

\end{CompactItemize}

\subsection{\cetshstk performance on AMD CPUs}
\label{sec:spec-cpu-generation}

\setlength{\tabcolsep}{2pt}              % tight cell padding
\newcommand{\rot}[1]{\rotatebox{90}{#1}}
\begin{table}[h]
  \centering
    \begin{tabular}{lrrrrrrrrr}
    \toprule
      \multicolumn{1}{c}{} & \rot{perlbench} & \rot{gcc} & \rot{mcf} & \rot{omnetpp} & \rot{xalancbmk} & \rot{x264} & \rot{deepsjeng} & \rot{leela} & \rot{xz} \\
    \midrule
      instructions ($\times 10^9$) & 1504 & 2315 & 2387 & 1132 & 1261 & 898 & 2263 & 2127 & 3351 \\
    \midrule
      returns / 1000 insts         & 9.1  & 15.5 & 16.7 & 29.5 & 12.5 & 3.7 & 19.8 & 29.4 & 1.4  \\
    \bottomrule
    \end{tabular}%
    \caption{\textbf{Dynamic instructions executed and return density for SPEC CPU2017 intspeed benchmark.} Benchmarks with higher return density (\eg \omnetpptt, \leelatt) incur higher overhead (\Cref{fig:spec17-shstk}).}
    \label{tbl:spec-returns}
\end{table}

We now briefly explain why we observe different \cetshstk overheads across the different SPEC benchmarks (\Cref{fig:spec17-shstk}) and why these overheads vary by CPU generation.

\medskip
\noindent\textbf{Why do programs like \leelatt show higher overhead than other programs?}
A reasonable expectation here is that \cetshstk performance overhead correlates with the frequency of call/return instructions executed by the program.
When we measure the return density of SPEC benchmarks, we observe exactly this---three
programs with the densest returns, \leelatt, \omnetpptt and \deepsjtt, each
execute roughly 20 or more returns per 1000 instructions (see \Cref{tbl:spec-returns}), and they show higher
overheads than other programs.

However, density alone is not a direct indicator of \cetshstk cost; it also matters whether the extra cost of \cetshstk-enabled calls and returns are on the critical path.
For example, the cost of the extra \cetshstk operations can be hidden if
there are long latency operations (\eg a memory access that resulted in a cache miss) in the critical path of the program.
Thus, the overhead of these three programs are not the same despite similar return densities.

\medskip
\noindent\textbf{Why do \leelatt and \deepsjtt on Zen 3/4 have double the overhead versus on Zen 5?}
The \cetshstk overhead for \leelatt is 11.6\% on Zen 3 and 5.3\% on Zen 5, and \deepsjtt follows the same pattern (\Cref{fig:spec17-shstk}). This difference comes from the higher op dispatch bandwidth on the Zen 5 (8 ops/cycle) versus Zen 3/4 (6 ops/cycle).

There are two factors that determine the frontend cost of dispatching extra ops from \cetshstk call/ret: (1) having empty dispatch slots and (2) the dispatch bandwidth.
On Zen 4 and Zen 5, \leelatt has enough empty slots, with about half of them being available for use.
Zen 5, however, has a wider dispatch bandwidth, which fills the empty slots better.
Concretely, \cetshstk fills only 6 of \leelatt's 50 empty slots per return on Zen 4 but a higher 19 of 88 on Zen 5.
This explains why we see the smaller overhead on Zen 5.

\medskip
\noindent\textbf{Why are \omnetpptt and \xalantt cheaper on Zen 3 than on Zen 5?}
The \cetshstk overhead for \omnetpptt is 3.1\% on Zen 3 but a larger 8.1\% on Zen 5, and \xalantt follows the same pattern (\Cref{fig:spec17-shstk}). Zen 4's overhead is even larger---although we isolate this to a Zen 4-specific micro-architectural bug that we uncovered and explain separately below. we now compare performance on Zen 3 and Zen 5.

The performance difference is primarily due to the effect of cache misses on \cetshstk-enabled programs. If a load on the critical path of a program misses the cache and waits for data from the memory hierarchy, \cetshstk's extra ops can be executed behind this latency without affecting program performance (at least until the retire queue becomes full). The Zen 3 with its smaller cache (16 MB L3), experiences exactly this. In contrast, Zen 5 has a larger cache (32 MB L3) which means the \omnetpptt baseline (without \cetshstk) does not have as many cache misses---and when \cetshstk is enabled, the extra ops show up as program-visible overhead.

Performance counters from the two executions support our observation.
We see that Zen 3 has high memory-bound backend stalls on \omnetpptt, but also that the same measurement on the Zen 5 indicates the program is significantly less memory-bound. Zen 5 halves \omnetpptt's long-latency loads, from 8.0 to 3.4 per thousand ops.

\para{Why are \omnetpptt and \xalantt so slow on Zen 4? (The Zen 4 bug)}
We'd expect Zen 4 to have similar \cetshstk overheads as Zen 3 on these programs, as both chips have similar design and configurations (e.g., cache sizes).
Yet, Zen 4 has the highest overhead among the three AMD CPUs.

We trace the root cause to a micro-architectural implementation bug in Zen 4's store-bypass prediction when \cetshstk is enabled. A specific \texttt{call-ret-call} code pattern surrounded by loads causes pipeline resynchronization (hereafter resync) and affects return address predictions.

We identified this bug by first examining the performance counters when running the \omnetpptt benchmark, which showed a $\approx1.5\times$ increase in resyncs and a $\approx15.3\times$ increase in return mispredictions.
The former indicates more pipeline clears, in which instructions are re-executed from the last retire point\footnote{We believe AMD's resync is identical to Intel's machine clear. We haven't found any AMD documentation of the perf event \texttt{resyncs\_or\_nc\_redirects}; the Linux \texttt{perf} description says only ``pipeline restarts not caused by branch mispredicts''.}, while the latter indicates inaccurate return target prediction. Both contribute to the observed overheads.

We then isolated a code sequence with (1) a return, (2) a series of loads, and (3) a short call with a subsequent return.
A microbenchmark with this pattern (\Cref{code:zen4-bug}) triggers the same resync (on the \reti at line \ref{line:zen4-call2}) and return mispredictions (all \reti instructions out of the nested functions \texttt{f30} to \texttt{f1}).
The effect appears only when the program has at least 24 fast loads (no cache misses) and the exact \calli-\reti-\calli ordering (lines \ref{line:zen4-call1} to \ref{line:zen4-call2}) is present.

\begin{figure}[t]
\centering
\begin{lstlisting}[style=gasstyle,escapechar=|,aboveskip=0pt,belowskip=0pt]
loop: /* call f1 in a loop */
f1: call f2 ; ret
f2: call f3 ; ret
/* ... */
f30: lfence
    call leaf|\label{line:zen4-call1}|
    /* rsi = a ptr to readable memory */
    .rept 24 ; mov rax, [rsi] ; .endr|\label{line:zen4-load}|
    call leaf /* leads to resync */|\label{line:zen4-call2}|
    ret
leaf: ret
\end{lstlisting}
\caption{\textbf{The microbenchmark that reproduces Zen 4 resync and return mispredictions.} Each iteration descends from \texttt{f1} to \texttt{f30} and then executes two \cetshstk-enabled call/return pairs separated by 24 loads. \texttt{lfence} makes resync more consistent, one per iteration.}
\label{code:zen4-bug}
\end{figure}

\textit{The source of the bug: }
Our hypothesis was that this resync was triggered by an incorrect prediction by the memory dependence predictor (MDP) only when \cetshstk is enabled.
The MDP is a unit that tries to identify younger loads that are independent of in-flight stores; this information is used by the speculative store bypass (SSB) unit to allow the load to speculatively execute prior to the store executing.
We tested our hypothesis by running this microbenchmark in two additional configurations: (1) with \cetshstk disabled and (2) with \cetshstk enabled but SSB disabled via an AMD-provided configuration bit~\cite{amd2023psf}. We found that both configurations do not trigger the resync and return mispredictions.

Since only \calli{}s (on line \ref{line:zen4-call1} or \ref{line:zen4-call2})
perform stores in this micro-benchmark (\Cref{code:zen4-bug}), it is one of the writes of the return address---to the normal or shadow stack---that is being bypassed.
The load mistakenly predicted to be independent is the \reti on line \ref{line:zen4-call2}, and thus either the read from the normal or the shadow stack is being mispredicted as independent and triggering the resync.
Thus, the Zen 4 MDP likely has a bug when tracking returns with \cetshstk.

The subsequent return misprediction is directly created by the resync on the return instruction. We find that the core's return predictor (Return Address Stack) becomes exactly off-by-one (\ie stack top is set to one entry below the correct top) after the resync on the first \reti, causing a chain of mispredictions as the current function stack returns.
We arrived at this conclusion by creating a modified benchmark---replacing the calls from \texttt{f1} to \texttt{f30} with \texttt{f1} recursively calling itself $M$ times before calling \texttt{f30}.
In this benchmark, we'd expect to see only one misprediction independent of the value of $M$ (at the top of the return stack), which is exactly what we observe in the performance counters.

\section{Insights and Takeaways}
\label{sec:insights}

\textit{When hardware ships a critical security feature, what hinders adoption and what
can implementers do to accelerate its adoption?}

This is relevant not just for \cetshstk, but also for upcoming hardware \shstk
designs such as ARM's GCS~\cite{arm-gcs} and RISC-V's
Zicfiss~\cite{riscv-cfi-shadowstack}.
We answer this using the insights from our analysis of \cetshstk's adoption.

\begin{enumerate}[wide]%, labelindent=0.5em]

\item A major challenge for \cetshstk has been the lack of a specification for
its software support, leading to divergent designs---each of which has
compatibility and/or security-related tradeoffs~(\S\ref{sec:implementation}).
This makes it difficult to create cross-platform solutions to application
compatibility challenges that crop up, for instance, when attempting to support
stack switching in Firefox~(\S\ref{sec:applications}).
We observe that the different \cetshstk software designs in Windows and Linux
each have their own pros and cons~(\S\ref{sec:implementation});
and we believe that implementers can converge on a single specification using the
best features from both, which would significantly aid the adoption of both GCS
and Zicfiss and provide universal solutions for compatibility challenges.

\item \cetshstk has faced a number of issues with adoption in open source OSes (\S\ref{sec:adoption}).
Unlike Windows, which can choose to implement support for a
feature throughout its software stack (kernel, standard library, compilers),
OSes such as Linux require coordination among multiple components
responsible for implementation, each of which
can veto adoption in practice.
We see this in the case of Alpine Linux, where its adoption of \cetshstk
is blocked on Musl libc's implementation, and developers have raised
similar objections for GCS and Zicfiss~\cite{musl-shstk-cost-benefit,
musl-shstk-riscv-contracts, musl-shstk-riscv-plans}.
This also manifests in other subtle ways: applications running on Linux distros
have no easy way to enable \shstk{}s, since the responsibility of enablement
gets passed around between components.
The same issues also apply to GCS and Zicfiss.
Engaging all developers that have a veto in the design of a software specification early in the process could help avoid some of these issues.

\item Implementing \cetshstk for complex runtimes, such as JITs, is not trivial: they require OS kernels to expose low-level interfaces to manipulate or map \shstk{}s.
This is visible in our Firefox changes (\S\ref{sec:applications})---%
a Windows port would have to fall back to a slower Fibers-based implementation,
since the ability to map custom \shstk{}s is not available.
While we overcame issues in Firefox, other runtimes such as
Go and Ruby require more complex interfaces, such as the ability to duplicate
\shstk{}s (\S\ref{subsec:applications-stack-switching}), which are currently not
exposed by any OS.
We believe support for similar hardware mitigations should account for these
complex runtimes from the start, and expose the interfaces they need.

\item The promise of a low-overhead hardware security solution by itself may not have sufficient
appeal to application developers and toolchain maintainers to encourage adoption.
As we see in \S\ref{sec:adoption}, it is easier for PyPI maintainers to ignore
the existence of \cetshstk than to take on the non-trivial challenge of
recompiling old binary blobs for \cetshstk-compatibility.
For simpler applications that do not need the ability to manipulate the \shstk,
making support and enablement transparent would help---allowing default
enablement without any developer support or maintenance.

\item Performance becomes an important bottleneck as hardware \shstk{}s see
more use with GCS and Zicfiss.
We see high performance overheads in certain hardware implementations of
\cetshstk (\S\ref{sec:performance}) due to specific micro-architectural
details, and we believe it is important that vendors test and optimize their
designs to encourage use in performance-critical applications.

\end{enumerate}

%-------------------------------------------------------------------------------
{
\bibliographystyle{IEEEtran}
\bibliography{bib}
}

\appendices

\section{Benchmark Setup}
\label{appendix:bench-setup}

\begin{table}[h]
  \centering
  \scriptsize
  \begin{tabular}{lll}
    \toprule
    \textbf{$\mu${}arch} & \textbf{Model} & \textbf{Year} \\
    \midrule
    Alder Lake & i7-12700K & 2022 \\
    Raptor Lake & i7-13700K & 2023 \\
    Lunar Lake & Ultra 7 256V & 2024 \\
    Zen 3 & Ryzen 7 5825U & 2022 \\
    Zen 4 & Ryzen 7 255 & 2025 \\
    Zen 5 & Ryzen 9 9955HX & 2025\\
    \bottomrule
  \end{tabular}
  \caption{Intel and AMD CPUs we investigated for \cetshstk.}
  \label{tbl:eval-machines}
\end{table}

\para{OS Config} Our operating system is Debian 13 (Trixie) and we always disable Linux transparent huge pages, which helps minimize noise on memory-intensive workloads. We disable hyperthreading and pin every machine's frequency at 4.0 GHz using \texttt{cpupower}, and on AMD, we had to additionally set the \texttt{amd-pstate} driver to its ``passive'' mode.

\newcommand{\greyrule}{\arrayrulecolor{black!30}\midrule\arrayrulecolor{black}}
\begin{table*}[t]
  \centering
  \footnotesize
  \setlength{\tabcolsep}{3pt}
  \begin{tabular}{l l rr rr >{\columncolor{black!10}}r l rr rr >{\columncolor{black!10}}r}
    \toprule
    & \multicolumn{6}{c}{\textbf{Zen 3} (+10 INT ops w/ \cetshstk)}
    & \multicolumn{6}{c}{\textbf{Raptor Lake} (+3 INT ops w/ \cetshstk)} \\
    \cmidrule(lr){2-7} \cmidrule(l){8-13}
    & & \multicolumn{2}{c}{filler only} & \multicolumn{2}{c}{+\,\calli/\reti} & \multicolumn{1}{c}{} &
      & \multicolumn{2}{c}{filler only} & \multicolumn{2}{c}{+\,\calli/\reti} & \multicolumn{1}{c}{} \\
    \cmidrule(lr){3-4} \cmidrule(lr){5-6} \cmidrule(lr){9-10} \cmidrule(lr){11-12}
    filler & bottleneck & \cetshstk off & on & \cetshstk off & on & \textbf{\makecell{\cetshstk \\ penalty}}
           & bottleneck & \cetshstk off & on & \cetshstk off & on & \textbf{\makecell{\cetshstk \\ penalty}} \\
    \midrule\midrule
    \multicolumn{13}{@{}l}{\emph{memory and dispatch}} \\
    \greyrule
    \texttt{mov [m],r} & store, 1/cyc & 64.00 & 64.00 & 65.00 & 66.00 & \textbf{1.00}
                       & store, 1/cyc & 64.01 & 64.01 & 65.01 & 66.01 & \textbf{1.00} \\
    \texttt{mov r,[m]} & load, 3/cyc   & 21.35 & 21.35 & 22.80 & 27.00 & \textbf{4.20}
                       & load, 3/cyc   & 21.34 & 21.34 & 21.67 & 22.00 & \textbf{0.33} \\
    \texttt{nop}       & dispatch, 6.0/cyc   & 10.69 & 10.69 & 12.33 & 15.06 & \textbf{2.73}
                       & dispatch, 5.7/cyc   & 11.22 & 11.22 & 14.51 & 14.56 & \textbf{0.05} \\
    \addlinespace
    \midrule\midrule
    \multicolumn{13}{@{}l}{\emph{integer}} \\
    \greyrule
    \texttt{imul r,r}  & ALU1, 1/cyc         & 64.00 & 64.00 & 64.00 & 67.00 & \textbf{3.00}
                       & port 1, 1/cyc       & 64.02 & 64.01 & 64.00 & 65.01 & \textbf{1.01} \\
    \texttt{add r,r}   & 4 ALUs, 4.0/cyc     & 16.01 & 16.01 & 16.56 & 22.00 & \textbf{5.44}
                       & 5 ALUs, 4.8/cyc    & 13.23 & 13.23 & 15.86 & 15.90 & \textbf{0.03} \\
    \addlinespace
    \midrule\midrule
    \multicolumn{13}{@{}l}{\emph{floating point}} \\
    \greyrule
    \texttt{vaddsd}    & FP units, 2/cyc    & 32.04 & 32.04 & 32.04 & 32.04 & \textbf{0.00}
                       & port 1\&5, 2/cyc    & 32.00 & 32.01 & 32.00 & 32.51 & \textbf{0.50} \\
    \bottomrule
  \end{tabular}
  \caption{\textbf{Cost of a \cetshstk-enabled \calli/\reti pair against the resources a program already saturates.} Each pattern is 64 independent copies of the filler, optionally followed by a \calli to a stub that returns; each pattern is unrolled 32 times in the loop. \emph{off}/\emph{on} describes the shadow stack state; \cetshstk penalty is the difference between +\,\calli/\reti \cetshstk on and off. The bottleneck column shows the saturated resource, and the measured filler rate (throughput), which approximately equals the width of the named resource.}
  \label{tbl:filler}
\end{table*}

\para{Build/Run Config}
For SPEC, we use the same binaries across the machines, statically compiled with GCC 14 and glibc version 2.41. We set glibc tunables (\texttt{glibc.cpu.hwcaps=SHSTK} and \texttt{glibc.cpu.x86\_shstk=on}) to force-enable \cetshstk for both SPEC and Firefox. We assign each SPEC program to one CPU core and Firefox to two CPU cores.

\section{Microbenchmark}
\label{appendix:ubench}

We provide details about the experiments discussed in
\S\ref{sec:shstk-uarch-overview}. The main question we answer here is ``what
does one \calli/\reti pair cost when \cetshstk is enabled, and which part of the
pipeline is responsible for any extra costs?''.

We design a microbenchmark to place \cetshstk's extra ops on the critical path
of a program, and study its costs.
The benchmark consists of loop running
\lstinline[style=gasstyle,basicstyle=\ttfamily\small]|call leaf; <N * filler>;| where filler is an
instruction chosen to saturate a particular micro-architectural resource in the
pipeline.
This ensures any \cetshstk ops that use that resource is on the
critical path of the benchmark.
Any additional cycles needed to execute this benchmark when \shstk is enabled
now represents a contended \shstk ops contending for this shared resource.

\Cref{tbl:filler} shows the \cetshstk penalty with various fillers.

\medskip
\para{Intel Raptor Lake} We see from \Cref{tbl:filler} that there are always visible overheads when port 1 is saturated, \eg 1 cycle with \texttt{imul} and half a cycle with \texttt{vaddsd}. We thus infer that one of the \cetshstk ops has dependency on port 1. However the penalty across various fillers is still very small explaining the low \shstk overheads in the macrobenchmarks~(\S\ref{sec:performance}).

When using \texttt{add} and \texttt{nop} fillers, we observe that \calli/\reti adds 2.5--3 cycles whether \cetshstk is disabled or enabled.
We believe this is because these fillers cannot fully saturate all ALUs leaving buffer/idle slots once \calli and \reti are introduced. The \cetshstk's extra ops can then fill the slack without adding any cost to the benchmark.
However, the same filler is more revealing about AMD's \cetshstk performance.

\medskip
\para{AMD Zen 3}
Zen 3 \cetshstk incurs more overhead than Raptor Lake overall.
Similar to Intel, Zen 3 has 4 ALUs in total and \texttt{imul} saturates ALU1.
Given that \cetshstk with \texttt{imul} adds 3 cycles (\Cref{tbl:filler}), we can hypothesize that 3 ops must be assigned to ALU1.

Furthermore, saturating all four ALUs with \texttt{add} shows that ALU throughput is not the only constraint.
We arrive at this conclusion because the \texttt{add} filler introduces more than 5 cycles with \cetshstk enabled; whereas the expected cost would be 2.5 cycles.

Using a filler \texttt{vaddsd}, the \cetshstk ops cost nothing on Zen 3, in comparison to half a cycle on Intel (\Cref{tbl:filler}).
Unlike Intel, modern AMD CPUs split the integer and FP units into two domains with separate schedulers, and none of the \cetshstk ops is FP-side, so they never enter the FP domain while the FP ops are served in parallel.
The \cetshstk extra ops on Zen therefore only contend with the integer operations.

%%%%%%%%%%%%%%%%%%%%%%%%%%%%%%%%%%%%%%%%%%%%%%%%%%%%%%%%%%%%%%%%%%%%%%%%%%%%%%%%
\end{document}